\documentclass[aps, pra, reprint, superscriptaddress, onecolumn, notitlepage, tightenlines, 11pt]{revtex4-2}

\usepackage{header}

\graphicspath{{graphics/}}

\begin{document}

\title{Fast Algorithms for Approximating Quantum Partition Functions}

\author{Ryan L. Mann}
\email{mail@ryanmann.org}
\homepage{http://www.ryanmann.org}
\affiliation{Centre for Quantum Software and Information, School of Computer Science, Faculty of Engineering \& Information Technology, University of Technology Sydney, NSW 2007, Australia}

\begin{abstract}
    We establish a fast algorithm for approximating partition functions of quantum spin systems at high temperature. In particular, we obtain a fully polynomial randomised approximation scheme whose runtime after linear-time preprocessing is quadratic in both the number of qubits and the inverse of the approximation error. Our approach is based on importance sampling of the cluster expansion of abstract polymer models via the tree-graph identity of Penrose. The resulting estimator is unbiased, and requires neither a truncation of the cluster expansion nor the computation of Ursell functions. For quantum spin systems, we represent the partition function as a polymer model whose polymers are sequences of Pauli interactions. We apply our algorithm to (1) Pauli spin systems, (2) general quantum spin systems, and (3) geometric spin systems with decaying interactions. For fixed locality, our condition on the inverse temperature is optimal up to a constant factor under complexity-theoretic assumptions.
\end{abstract}

\maketitle

{
\hypersetup{linkcolor=black}
\tableofcontents
}

\section{Introduction}
\label{section:Introduction}

The partition function of a quantum spin system determines its properties in thermal equilibrium, and approximating it is a central problem in statistical physics and computational complexity theory. The polymer model formalism provides a general framework for developing efficient approximation algorithms for partition functions~\cite{gruber1971general, kotecky1986cluster}. The principal algorithmic technique within this framework is the cluster expansion, which was developed as an algorithmic tool for classical spin systems such as the hardcore and Potts models~\cite{helmuth2020algorithmic, jenssen2020algorithms, borgs2023efficient}, and has since been applied to quantum spin systems at high temperature~\cite{mann2021efficient}, to stable quantum perturbations of classical spin systems at low temperature~\cite{helmuth2023efficient}, and to weakly-interacting quantum spin systems at arbitrary temperature~\cite{mann2026efficient}. These algorithms compute a truncation of the cluster expansion by enumerating all clusters up to logarithmic size, and as such are limited to bounded-degree settings, with runtimes whose polynomial degree grows logarithmically with the maximum degree. For classical spin systems, fast algorithms that avoid enumeration have been obtained via Markov chains on polymer configurations~\cite{chen2021fast, galanis2022fast, blanca2024fast}, and these have been extended to stoquastic spin systems~\cite{mann2026afast}. However, these require the polymer weights to be non-negative, which is not the case for general quantum spin systems.

Both of these limitations can be avoided by sampling terms of the cluster expansion rather than enumerating them, as in algorithms based on importance sampling~\cite{chen2025convergence, putterman2026quantum} and Markov chain methods~\cite{sanchez2026efficient}. In particular, for quantum spin systems on $n$ qubits at high temperature, the algorithm of Ref.~\cite{putterman2026quantum} applies to Pauli interactions with runtime $\widetilde{O}(n^3\epsilon^{-3})$, while that of Ref.~\cite{sanchez2026efficient} applies to $D$-dimensional lattice systems with runtime $\widetilde{O}(n^{3+1/D}\epsilon^{-3})$, where $\epsilon$ is the approximation error. Quantum algorithms based on thermal state preparation provide an alternative approach~\cite{chen2023efficient, ding2025efficient, gilyen2024quantum}. For quantum spin systems at high temperature, the algorithm of Ref.~\cite{bergamaschi2026fast} applies to general interactions with polynomial complexity, while that of Ref.~\cite{rouze2026optimal} applies to $D$-dimensional lattice systems with complexity $\widetilde{O}(n^3\epsilon^{-2})$ for geometrically local interactions and $\widetilde{O}(n^4\epsilon^{-2})$ for interactions decaying sufficiently fast with distance.

In this paper, we establish a fully polynomial randomised approximation scheme for the partition function of quantum spin systems on $n$ qubits with $k$-local Pauli interactions at inverse temperature $\abs{\beta}\leq1/\max\{2\sqrt{e}\norm{\Phi},\sqrt{6e\norm{\Phi}k}\}$, with runtime $O(n^2\epsilon^{-2})$ after linear-time preprocessing. Here, $\norm{\Phi}$ denotes the maximum total norm of the interactions acting on any qubit, each of which has norm at most one. Our condition on the inverse temperature improves on that of Ref.~\cite{putterman2026quantum}, which requires $\abs{\beta}\leq1/(512e\max\{\norm{\Phi},\sqrt{\norm{\Phi}k}\})$, and our runtime improves on those of Refs.~\cite{putterman2026quantum, sanchez2026efficient}, as well as on the complexity of the quantum algorithm of Ref.~\cite{rouze2026optimal}. For fixed $k$, our condition is optimal up to a constant factor under the assumption that $\mathrm{RP}\neq\mathrm{NP}$~\cite{sly2014counting, galanis2016inapproximability}. Further, there are Pauli spin systems whose free energy is non-analytic in the thermodynamic limit at $\beta=\Theta(1/\max\{\norm{\Phi},\sqrt{\norm{\Phi}k}\})$~\cite{putterman2026quantum}, and so no algorithm based on the convergence of the cluster expansion can improve on our condition by more than a constant factor.

By expanding the interactions in the Pauli basis, our result extends to general quantum spin systems with $k$-local interactions at inverse temperature $\abs{\beta}\leq1/(2^{k+1}\sqrt{e}\norm{\Phi})$, with runtime $O(n^2\epsilon^{-2})$ after linear-time preprocessing for fixed $k$. Note that our condition depends on the interactions only through $\norm{\Phi}$, and so our algorithm applies to systems whose interactions are neither geometrically local nor of bounded degree. For example, it applies to $2$-local spin systems in $D$ dimensions whose interactions decay polynomially in the distance with exponent $\zeta>D$, which is precisely the regime in which $\norm{\Phi}$ is bounded independently of $n$.

Our approach is based on importance sampling of the cluster expansion of abstract polymer models that admit a suitable polymer sampler. In particular, we use the tree-graph identity of Penrose~\cite{penrose1967convergence} to express the cluster expansion as a sum over trees, which we sample using the polymer sampler, and we bound the second moment of the resulting estimator using the convergence criterion of Fern\'andez and Procacci~\cite{fernandez2007cluster}. The resulting estimator is unbiased, and requires neither a truncation of the cluster expansion nor the computation of Ursell functions. In Ref.~\cite{mann2026bfast}, a related approach based on Viennot's theory of heaps of pieces~\cite{viennot1986heaps} was used to obtain a fast algorithm for permanents of permutationally-dominant matrices. For quantum spin systems, we apply our approach to a polymer model representation of the partition function in which the polymers are connected sequences of Pauli interactions, which we sample via an adaptation of the polymer sampler of Ref.~\cite{putterman2026quantum}. For Pauli spin systems, the resulting estimator has expected runtime $O(k^2)$ after linear-time preprocessing and second moment $O(n^2/k^2)$.

This paper is structured as follows. In Section~\ref{section:Preliminaries}, we introduce the necessary preliminaries. Then, in Section~\ref{section:ApproximationAlgorithms}, we establish a randomised approximation algorithm for the partition function of abstract polymer models based on importance sampling of the cluster expansion. In Section~\ref{section:Applications}, we apply our algorithm to Pauli spin systems, general quantum spin systems, and geometric spin systems with decaying interactions. Finally, we conclude in Section~\ref{section:ConclusionOutlook} with some remarks and open problems.

\section{Preliminaries}
\label{section:Preliminaries}

\subsection{Graph Theory}
\label{section:GraphTheory}

Let $G$ be a graph with vertex set $V(G)$ and edge set $E(G)$. A \emph{spanning subgraph} of $G$ is a subgraph of $G$ with vertex set $V(G)$, and a \emph{spanning tree} of $G$ is a spanning subgraph of $G$ that is a tree. Let $H$ be a graph with a total order $\prec$ on its vertices, and let $T$ be a spanning tree of $H$ rooted at its first vertex $r$. For each vertex $v \in V(T)$, let $d(v)$ denote the distance from $r$ to $v$ in $T$, and, for each vertex $v \in V(T){\setminus}\{r\}$, let $p(v)$ denote the parent of $v$. $T$ is called a \emph{Penrose tree} of $H$ if $H$ has no edge $\{u,v\}$ with $d(u)=d(v)$, or with $d(u)=d(v)-1$ and $u \prec p(v)$. We denote the set of Penrose trees of $H$ by $\mathcal{T}_\mathrm{P}(H)$.

A \emph{multihypergraph} is a graph in which multiple edges between vertices and edges between any number of vertices are permitted. We assume that the edges in a multihypergraph are uniquely labelled, and that its vertices and edges are totally ordered. We denote the order of a multihypergraph $G$ by $\abs{G}\coloneqq\abs{V(G)}$ and its size by $\norm{G}\coloneqq\abs{E(G)}$. The \emph{rank} of $G$ is the maximum cardinality of an edge of $G$. For each vertex $v \in V(G)$, we denote the edges containing $v$ by $E_v\coloneqq\{e \in E(G) \mid v \in e\}$.

\subsection{Abstract Polymer Models}
\label{section:AbstractPolymerModels}

Let $V$ be a finite set. An \emph{abstract polymer model} on $V$ is a triple $\mathcal{P}=(\mathcal{C},w,\sim)$, where $\mathcal{C}$ is a countable set of objects called \emph{polymers}, each polymer $\gamma\in\mathcal{C}$ being assigned a non-empty subset $\bar{\gamma} \subseteq V$ called its \emph{support}, $w:\mathcal{C}\to\mathbb{C}$ is a function that assigns to each polymer $\gamma\in\mathcal{C}$ a complex weight $w_\gamma$, and $\sim$ is the symmetric compatibility relation defined by $\gamma\sim\gamma'$ if and only if $\bar{\gamma}\cap\bar{\gamma}'=\varnothing$. For each $u \in V$, let $\mathcal{C}_u\coloneqq\{\gamma\in\mathcal{C} \mid u\in\bar{\gamma}\}$ denote the set of polymers whose support contains $u$. A set of polymers is called \emph{admissible} if the polymers in the set are all pairwise compatible. Note that the empty set is admissible. Let $\mathcal{G}$ denote the collection of all admissible sets of polymers. The \emph{partition function} of $\mathcal{P}$ is defined by
\begin{equation}
    Z_\mathcal{P} \coloneqq \sum_{\Gamma\in\mathcal{G}}\prod_{\gamma\in\Gamma}w_\gamma. \notag
\end{equation}

We now introduce the notion of a polymer sampler.

\begin{definition}[Polymer sampler]
    Let $\mathcal{P}=(\mathcal{C},w,\sim)$ be an abstract polymer model on a finite set $V$, and, for each $u \in V$, let $\mu_u$ be a probability distribution on $\{\varnothing\}\cup\mathcal{C}_u$ such that $\mu_u(\gamma)>0$ for all $\gamma\in\mathcal{C}_u$ with $w_\gamma\neq0$. A \emph{polymer sampler} for $\mathcal{P}$ is a randomised algorithm that, given $u \in V$, outputs a sample from $\mu_u$, where each polymer $\gamma$ is output together with its support $\bar{\gamma}$, its weight $w_\gamma$, and $\mu_x(\gamma)$ for all $x\in\bar{\gamma}$.
\end{definition}

We introduce the following condition on a polymer sampler.

\begin{definition}[Polymer sampler condition]
    Let $\mathcal{P}=(\mathcal{C},w,\sim)$ be an abstract polymer model on a finite set $V$ with a polymer sampler, and let $\alpha,\eta>0$. The polymer sampler satisfies the \emph{$(\alpha,\eta)$-polymer sampler condition} if, for all $\gamma\in\mathcal{C}$ and all $u\in\bar{\gamma}$,
    \begin{equation}
        \mu_u(\gamma) \geq \frac{1}{\eta}\abs{w_\gamma}e^{\alpha\abs{\bar{\gamma}}}. \notag
    \end{equation}
\end{definition}

Note that the $(\alpha,\eta)$-polymer sampler condition also bounds the polymer weights. In particular, since $\mu_u$ is a probability distribution on $\{\varnothing\}\cup\mathcal{C}_u$, for all $u \in V$,
\begin{equation}
    \sum_{\gamma\in\mathcal{C}_u}\abs{w_\gamma}e^{\alpha\abs{\bar{\gamma}}} \leq \eta\sum_{\gamma\in\mathcal{C}_u}\mu_u(\gamma) \leq \eta. \notag
\end{equation}

\subsection{Cluster Expansion}
\label{section:ClusterExpansion}

We now define the cluster expansion~\cite{kotecky1986cluster, friedli2017statistical}. Let $\Gamma$ be a non-empty ordered tuple of polymers. The \emph{incompatibility graph} $H_\Gamma$ of $\Gamma$ is the graph whose vertices are the entries of $\Gamma$, with an edge between two distinct entries if and only if their polymers are incompatible. $\Gamma$ is called a \emph{cluster} if its incompatibility graph $H_\Gamma$ is connected. Let $\mathcal{G}_\mathrm{C}$ denote the set of all clusters of polymers from $\mathcal{C}$. The \emph{cluster expansion} is a formal power series for $\log(Z_\mathcal{P})$ in the variables $w_\gamma$, defined by
\begin{equation}
    \log(Z_\mathcal{P}) \coloneqq \sum_{\Gamma\in\mathcal{G}_\mathrm{C}}\varphi(H_\Gamma)\prod_{\gamma\in\Gamma}w_\gamma, \notag
\end{equation}
where $\varphi(H)$ denotes the \emph{Ursell function} of a graph $H$, defined by
\begin{equation}
    \varphi(H) \coloneqq \frac{1}{\abs{H}!}\sum_{\substack{S \subseteq E(H) \\ \text{spanning} \\ \text{connected}}}(-1)^\abs{S}. \notag
\end{equation}

The following lemma, known as the tree-graph identity~\cite{penrose1967convergence, fernandez2007cluster}, expresses the Ursell function in terms of the number of Penrose trees.

\begin{lemma}
    \label{lemma:TreeGraphIdentity}
    Let $H$ be a graph whose vertices are ordered. Then
    \begin{equation}
        \varphi(H) = \frac{(-1)^{\abs{H}-1}}{\abs{H}!}\abs{\mathcal{T}_\mathrm{P}(H)}. \notag
    \end{equation}
\end{lemma}

Let $\mathcal{T}$ denote the set of spanning trees of the incompatibility graphs of clusters, rooted at their first vertex. For $T\in\mathcal{T}$, we denote its cluster by $\Gamma_T$, its root by $r$, and the polymer of each vertex $v \in V(T)$ by $\gamma_v$. We assign to each tree in $\mathcal{T}$ its contribution to the cluster expansion. Define $\Psi:\mathcal{T}\to\mathbb{C}$ by
\begin{equation}
    \Psi(T) \coloneqq
    \begin{cases}
        \frac{(-1)^{\abs{T}-1}}{\abs{T}!}\prod_{v \in V(T)}w_{\gamma_v} & \text{if $T\in\mathcal{T}_\mathrm{P}(H_{\Gamma_T})$,} \\
        0 & \text{otherwise.}
    \end{cases} \notag
\end{equation}

The following lemma expresses the cluster expansion as a sum over $\mathcal{T}$.

\begin{lemma}
    \label{lemma:TreeRepresentation}
    Let $\mathcal{P}=(\mathcal{C},w,\sim)$ be an abstract polymer model such that $\sum_{T\in\mathcal{T}}\abs{\Psi(T)}<\infty$. Then the cluster expansion converges absolutely to a logarithm of $Z_\mathcal{P}$, given by
    \begin{equation}
        \log(Z_\mathcal{P}) = \sum_{T\in\mathcal{T}}\Psi(T). \notag
    \end{equation}
\end{lemma}

\begin{proof}
    Since $\Psi$ is constant on $\mathcal{T}_\mathrm{P}(H_\Gamma)$ for all $\Gamma\in\mathcal{G}_\mathrm{C}$, by grouping the trees in $\mathcal{T}$ according to their clusters and applying Lemma~\ref{lemma:TreeGraphIdentity},
    \begin{equation}
        \sum_{\Gamma\in\mathcal{G}_\mathrm{C}}\abs{\varphi(H_\Gamma)}\prod_{\gamma\in\Gamma}\abs{w_\gamma} = \sum_{T\in\mathcal{T}}\abs{\Psi(T)} < \infty. \notag
    \end{equation}
    Hence, the cluster expansion converges absolutely, and so does the power series expansion of its exponential. Therefore, by the formal identity $\exp(\log(Z_\mathcal{P}))=Z_\mathcal{P}$~\cite{friedli2017statistical}, the cluster expansion converges to a logarithm of $Z_\mathcal{P}$. Further, by the same grouping,
    \begin{equation}
        \log(Z_\mathcal{P}) = \sum_{\Gamma\in\mathcal{G}_\mathrm{C}}\varphi(H_\Gamma)\prod_{\gamma\in\Gamma}w_\gamma = \sum_{T\in\mathcal{T}}\Psi(T). \notag
    \end{equation}
    This completes the proof.
\end{proof}

For $\gamma\in\mathcal{C}$, let $\mathcal{T}_\gamma$ denote the set of trees $T\in\mathcal{T}$ such that $T\in\mathcal{T}_\mathrm{P}(H_{\Gamma_T})$ and the root of $T$ has polymer $\gamma$. The following lemma, which follows from the convergence criterion of Fern\'andez and Procacci~\cite{fernandez2007cluster}, bounds the sum over Penrose trees rooted at a given polymer.

\begin{lemma}
    \label{lemma:PenroseTreeBound}
    Let $\mathcal{P}=(\mathcal{C},w,\sim)$ be an abstract polymer model on a finite set $V$, and let $a>0$ be such that, for all $u \in V$,
    \begin{equation}
        \sum_{\gamma\in\mathcal{C}_u}\abs{w_\gamma}e^{a\abs{\bar{\gamma}}} \leq e^a-1. \notag
    \end{equation}
    Then, for all $\gamma\in\mathcal{C}$,
    \begin{equation}
        \sum_{T\in\mathcal{T}_\gamma}\frac{1}{(\abs{T}-1)!}\prod_{v \in V(T)}\abs{w_{\gamma_v}} \leq \abs{w_\gamma}e^{a\abs{\bar{\gamma}}}. \notag
    \end{equation}
\end{lemma}

\begin{proof}
    For $\gamma\in\mathcal{C}$, let $\mathcal{G}_\mathrm{C}(\gamma)$ denote the set of clusters whose first entry is $\gamma$, and let $\mathcal{N}(\gamma)$ denote the set of polymers that are incompatible with $\gamma$. By grouping the trees in $\mathcal{T}_\gamma$ according to their clusters and applying Lemma~\ref{lemma:TreeGraphIdentity},
    \begin{equation}
        \sum_{T\in\mathcal{T}_\gamma}\frac{1}{(\abs{T}-1)!}\prod_{v \in V(T)}\abs{w_{\gamma_v}} = \sum_{\Gamma\in\mathcal{G}_\mathrm{C}(\gamma)}\abs{H_\Gamma}\abs{\varphi(H_\Gamma)}\prod_{\gamma'\in\Gamma}\abs{w_{\gamma'}}. \notag
    \end{equation}
    By the convergence criterion of Fern\'andez and Procacci~\cite[Theorem~1]{fernandez2007cluster}, it suffices to show that, for all $\gamma\in\mathcal{C}$,
    \begin{equation}
        \sum_{\substack{\Gamma\in\mathcal{G} \\ \Gamma\subseteq\mathcal{N}(\gamma)}}\prod_{\gamma'\in\Gamma}\abs{w_{\gamma'}}e^{a\abs{\bar{\gamma}'}} \leq e^{a\abs{\bar{\gamma}}}. \notag
    \end{equation}
    Note that each polymer in an admissible set $\Gamma\subseteq\mathcal{N}(\gamma)$ has support intersecting $\bar{\gamma}$, and distinct polymers in $\Gamma$ have disjoint supports. Therefore,
    \begin{equation}
        \sum_{\substack{\Gamma\in\mathcal{G} \\ \Gamma\subseteq\mathcal{N}(\gamma)}}\prod_{\gamma'\in\Gamma}\abs{w_{\gamma'}}e^{a\abs{\bar{\gamma}'}} \leq \prod_{u\in\bar{\gamma}}\left(1+\sum_{\gamma'\in\mathcal{C}_u}\abs{w_{\gamma'}}e^{a\abs{\bar{\gamma}'}}\right) \leq e^{a\abs{\bar{\gamma}}}, \notag
    \end{equation}
    where the last inequality follows by assumption. This completes the proof.
\end{proof}

\subsection{Quantum Spin Systems}
\label{section:QuantumSpinSystems}

A \emph{quantum spin system} $\mathcal{S}$ is modelled by a multihypergraph $G$. At each vertex $v$ of $G$, there is a $2$-dimensional Hilbert space $\mathcal{H}_v$. The Hilbert space on the multihypergraph is given by $\mathcal{H}_G\coloneqq\bigotimes_{v \in V(G)}\mathcal{H}_v$. An interaction $\Phi$ assigns a self-adjoint operator $\Phi(e)$ on $\bigotimes_{v \in e}\mathcal{H}_v$ to each edge $e$ of $G$. The Hamiltonian of $\mathcal{S}$ is defined by $H_\mathcal{S}\coloneqq\sum_{e \in E(G)}\Phi(e)$. At inverse temperature $\beta$, the \emph{partition function} $Z_\mathcal{S}$ is defined by $Z_\mathcal{S}\coloneqq\Tr[e^{-\beta H_\mathcal{S}}]$. We write $\mathcal{S}=(\Phi,\beta)$ for a quantum spin system on a multihypergraph $G$ with interaction $\Phi$ and inverse temperature $\beta$. We assume that the trace is normalised so that $\Tr[\mathbb{I}]=1$, which is equivalent to rescaling the partition function by a multiplicative factor. The \emph{norm} of the interaction $\Phi$ is defined by $\norm{\Phi}\coloneqq\max_{v \in V(G)}\sum_{e \in E_v}\norm{\Phi(e)}$, where $\norm{\Phi(e)}$ denotes the operator norm of $\Phi(e)$. We assume that $\norm{\Phi(e)}\leq1$ for all $e \in E(G)$, which can always be achieved by rescaling the inverse temperature. Further, we assume that $\beta\neq0$ and $\norm{\Phi}>0$, since otherwise $Z_\mathcal{S}=1$.

A \emph{Pauli operator} on $\mathcal{H}_G$ is a tensor product of operators from $\{\mathbb{I},X,Y,Z\}$. The \emph{support} $\operatorname{supp}(P)$ of a Pauli operator $P$ is the set of vertices on which $P$ acts non-trivially. For $U \subseteq V(G)$, we denote by $\mathsf{P}(U)$ the set of Pauli operators $P$ with $\operatorname{supp}(P) \subseteq U$. Note that $\mathsf{P}(V(G))$ is an orthonormal basis for the operators on $\mathcal{H}_G$ with respect to the Hilbert--Schmidt inner product. A quantum spin system $\mathcal{S}=(\Phi,\beta)$ on a multihypergraph $G$ is called a \emph{Pauli spin system} if each interaction $\Phi(e)$ is a non-zero multiple of a Pauli operator $P_e$ with $\operatorname{supp}(P_e)=e$. We assume that the Pauli operators of distinct edges are distinct.

\subsection{Approximation Schemes}
\label{section:ApproximationSchemes}

Let $\epsilon>0$. A \emph{multiplicative $\epsilon$-approximation} to a complex number $z$ is a complex number $\hat{z}$ such that $\abs{z-\hat{z}}\leq\epsilon\abs{z}$. A \emph{fully polynomial randomised approximation scheme} for a sequence of complex numbers $(z_n)_{n\in\mathbb{N}}$ is a randomised algorithm that, for any $n$ and any $0<\epsilon\leq1$, outputs a multiplicative $\epsilon$-approximation to $z_n$ with probability at least $\frac{2}{3}$, in time polynomial in $n$ and $\epsilon^{-1}$. We work in the real-RAM model of computation, in which arithmetic operations on complex numbers, evaluations of elementary functions, and samples of uniformly random numbers in $[0,1]$ each take unit time.

\section{Approximation Algorithms}
\label{section:ApproximationAlgorithms}

In this section we establish a randomised approximation algorithm for the partition function of abstract polymer models based on importance sampling of the cluster expansion. Our algorithm samples spanning trees of the incompatibility graphs of clusters using a polymer sampler, and we bound the second moment of the resulting estimator using the convergence criterion of Fern\'andez and Procacci~\cite{fernandez2007cluster}. Sampling the cluster expansion has also been considered in Refs.~\cite{chen2025convergence, putterman2026quantum} for quantum partition functions, by importance sampling a truncation of the expansion, and in Ref.~\cite{sanchez2026efficient} for abstract polymer models, by a Markov chain on clusters. Our estimator instead samples trees via the tree-graph identity of Penrose, and requires neither a truncation of the cluster expansion nor the computation of Ursell functions.

\subsection{Tree Sampler}
\label{section:TreeSampler}

In this section we introduce the tree sampler, an algorithm for sampling from a distribution $\nu$ on $\mathcal{T}$, using the polymer sampler as a subroutine.

Let $\mathcal{P}=(\mathcal{C},w,\sim)$ be an abstract polymer model on a finite set $V$ with a polymer sampler, and let $\theta>0$. Let $\nu$ denote the probability distribution on $\{\varnothing\}\cup\mathcal{T}$ defined by
\begin{equation}
    \nu(T) \coloneqq \frac{\theta^{\abs{T}-1}}{\abs{V}(\abs{T}-1)!}e^{-\theta\abs{\bar{\gamma}_r}}\left(\sum_{u\in\bar{\gamma}_r}\mu_u(\gamma_r)\right)\prod_{v \in V(T){\setminus}\{r\}}e^{-\theta\abs{\bar{\gamma}_v}}\left(\sum_{u\in\bar{\gamma}_{p(v)}}\mu_u(\gamma_v)\right), \notag
\end{equation}
for $T\in\mathcal{T}$ and $\nu(\varnothing)\coloneqq1-\sum_{T\in\mathcal{T}}\nu(T)$.

\begin{definition}[Tree sampler]
    Let $\mathcal{P}=(\mathcal{C},w,\sim)$ be an abstract polymer model on a finite set $V$ with a polymer sampler, and let $\theta>0$. The \emph{tree sampler} is the following randomised algorithm:
    \begin{enumerate}
        \item Choose $u \in V$ uniformly at random, and sample $\gamma\sim\mu_u$ using the polymer sampler.
        \item Choose one of the following:
        \begin{enumerate}
            \item If $\gamma=\varnothing$, return $\varnothing$.
            \item Otherwise, initialise a tree $T$ consisting of a root with polymer $\gamma$, and a queue $Q$ containing the root.
        \end{enumerate}
        \item While $Q\neq\varnothing$:
        \begin{enumerate}
            \item Remove a vertex $v$ from $Q$, and let $\gamma_v$ denote its polymer.
            \item Sample $\ell\sim\operatorname{Poi}(\theta\abs{\bar{\gamma}_v})$.
            \item Repeat the following $\ell$ times:
            \begin{enumerate}
                \item Choose $u\in\bar{\gamma}_v$ uniformly at random, and sample $\gamma\sim\mu_u$ using the polymer sampler.
                \item Choose one of the following:
                \begin{enumerate}
                    \item If $\gamma=\varnothing$, return $\varnothing$.
                    \item Otherwise, add a vertex with polymer $\gamma$ to $T$ as a child of $v$, and add it to $Q$.
                \end{enumerate}
            \end{enumerate}
        \end{enumerate}
        \item Order the vertices of $T$ with the root first and the remaining vertices in a uniformly random order, and return $T$.
    \end{enumerate}
\end{definition}

The following lemma establishes the output distribution of the tree sampler and bounds its expected runtime.

\begin{lemma}
    \label{lemma:TreeSampler}
    Let $\mathcal{P}=(\mathcal{C},w,\sim)$ be an abstract polymer model on a finite set $V$ with a polymer sampler of expected runtime at most $\tau$, and let $\delta>0$ be such that, for all $u \in V$, the polymer sampler outputs $\varnothing$ with probability at least $\delta$. Then, for all $\theta>0$, the tree sampler has output distribution $\nu$ and expected runtime $O(\tau\delta^{-1})$.
\end{lemma}

\begin{proof}
    We first show that the output distribution of the tree sampler is $\nu$. Let $T\in\mathcal{T}$, and let $C_v$ denote the children of each vertex $v \in V(T)$. The root has polymer $\gamma_r$ with probability $\frac{1}{\abs{V}}\sum_{u\in\bar{\gamma}_r}\mu_u(\gamma_r)$. Each vertex $v$ has $\abs{C_v}$ children with probability $e^{-\theta\abs{\bar{\gamma}_v}}(\theta\abs{\bar{\gamma}_v})^\abs{C_v}/\abs{C_v}!$, and each vertex $v \in V(T){\setminus}\{r\}$ has polymer $\gamma_v$ with probability $\frac{1}{\abs{\bar{\gamma}_{p(v)}}}\sum_{u\in\bar{\gamma}_{p(v)}}\mu_u(\gamma_v)$. The tree sampler outputs $T$ if it adds the children of each vertex $v$ in any of their $\abs{C_v}!$ orders and then orders the non-root vertices as in $T$, which occurs with probability $1/(\abs{T}-1)!$. Therefore, since $\sum_{v \in V(T)}\abs{C_v}=\abs{T}-1$, the tree sampler outputs $T$ with probability
    \begin{equation}
        \frac{\sum_{u\in\bar{\gamma}_r}\mu_u(\gamma_r)}{\abs{V}}\left(\prod_{v \in V(T)}\frac{e^{-\theta\abs{\bar{\gamma}_v}}(\theta\abs{\bar{\gamma}_v})^\abs{C_v}}{\abs{C_v}!}\right)\left(\prod_{v \in V(T){\setminus}\{r\}}\frac{\sum_{u\in\bar{\gamma}_{p(v)}}\mu_u(\gamma_v)}{\abs{\bar{\gamma}_{p(v)}}}\right)\frac{\prod_{v \in V(T)}\abs{C_v}!}{(\abs{T}-1)!} = \nu(T). \notag
    \end{equation}
    Otherwise, the tree sampler outputs $\varnothing$. Hence, the output distribution of the tree sampler is $\nu$.

    Finally, we bound the expected runtime of the tree sampler. Each run of the polymer sampler returns $\varnothing$ with probability at least $\delta$. Since the tree sampler terminates once a run of the polymer sampler returns $\varnothing$, it runs the polymer sampler at least $m$ times with probability at most $(1-\delta)^{m-1}$, and so, since each run has expected runtime at most $\tau$, the expected total runtime of these runs is at most
    \begin{equation}
        \tau\sum_{m=1}^\infty(1-\delta)^{m-1} = \tau\delta^{-1}. \notag
    \end{equation}
    Each element of the support of a polymer can be chosen uniformly at random in time $O(1)$, each Poisson sample can be generated in expected time $O(1)$~\cite{devroye1986nonuniform}, and the vertices can be ordered in linear time. The total expected runtime of the tree sampler is therefore $O(\tau\delta^{-1})$. This completes the proof.
\end{proof}

\subsection{Cluster Estimator}
\label{section:ClusterEstimator}

In this section we introduce the cluster estimator, an algorithm for estimating $\log(Z_\mathcal{P})$, using the tree sampler as a subroutine.

\begin{definition}[Cluster estimator]
    Let $\mathcal{P}=(\mathcal{C},w,\sim)$ be an abstract polymer model on a finite set $V$ with a polymer sampler, and let $\theta>0$. The \emph{cluster estimator} is the following randomised algorithm:
    \begin{enumerate}
        \item Run the tree sampler to obtain $T$.
        \item Choose one of the following:
        \begin{enumerate}
            \item If $T=\varnothing$, return $0$.
            \item Otherwise, return $\Psi(T)/\nu(T)$.
        \end{enumerate}
    \end{enumerate}
\end{definition}

Let $\mathcal{P}=(\mathcal{C},w,\sim)$ be an abstract polymer model on a finite set $V$ with a polymer sampler, and let $\theta>0$. For $\gamma\in\mathcal{C}$, define
\begin{equation}
    \hat{w}_\gamma \coloneqq
    \begin{cases}
        \frac{\abs{w_\gamma}^2e^{\theta\abs{\bar{\gamma}}}}{\theta\min_{u\in\bar{\gamma}}\mu_u(\gamma)} & \text{if $w_\gamma\neq0$,} \\
        0 & \text{otherwise.}
    \end{cases} \notag
\end{equation}

The following lemma bounds the expected runtime of the cluster estimator, and bounds the second moment of its output by a sum over Penrose trees with weights $\hat{w}$.

\begin{lemma}
    \label{lemma:ClusterEstimator}
    Let $\mathcal{P}=(\mathcal{C},w,\sim)$ be an abstract polymer model on a finite set $V$ with a polymer sampler of expected runtime at most $\tau$, and let $\delta>0$ be such that, for all $u \in V$, the polymer sampler outputs $\varnothing$ with probability at least $\delta$. Then, for all $\theta>0$, the cluster estimator has expected runtime $O(\tau\delta^{-2})$, and its output $X$ satisfies
    \begin{equation}
        \mathbb{E}[\abs{X}^2] \leq \theta\abs{V}\sum_{\gamma\in\mathcal{C}}\frac{1}{\abs{\bar{\gamma}}}\sum_{T\in\mathcal{T}_\gamma}\frac{1}{(\abs{T}-1)!}\prod_{v \in V(T)}\hat{w}_{\gamma_v}. \notag
    \end{equation}
\end{lemma}

\begin{proof}
    We first bound the expected runtime of the cluster estimator. By Lemma~\ref{lemma:TreeSampler}, the tree sampler has expected runtime $O(\tau\delta^{-1})$. If the tree sampler returns $T\in\mathcal{T}$, then $\Psi(T)$ and $\nu(T)$ can be computed in time $O(\abs{T}\sum_{v \in V(T)}\abs{\bar{\gamma}_v})$, where $\abs{T}$ is at most the number of runs of the polymer sampler, and each support has expected size at most $\tau$. For all $m\in\mathbb{Z}^+$, the tree sampler runs the polymer sampler at least $m$ times with probability at most $(1-\delta)^{m-1}$, and so the expected number of runs after any given run is at most $\delta^{-1}$. Therefore, the cluster estimator has expected runtime
    \begin{equation}
        O\left(\tau\delta^{-1}+\tau\sum_{m=1}^\infty\left(m+\delta^{-1}\right)(1-\delta)^{m-1}\right) = O(\tau\delta^{-2}). \notag
    \end{equation}

    We next bound the second moment of $X$. Let $T\in\mathcal{T}$ be such that $\Psi(T)$ is non-zero. Then, since adjacent polymers in $T$ are incompatible,
    \begin{equation}
        \nu(T) \geq \frac{\abs{\bar{\gamma}_r}\theta^{\abs{T}-1}}{\abs{V}(\abs{T}-1)!}\prod_{v \in V(T)}e^{-\theta\abs{\bar{\gamma}_v}}\min_{u\in\bar{\gamma}_v}\mu_u(\gamma_v) > 0. \notag
    \end{equation}
    By Lemma~\ref{lemma:TreeSampler}, and since $(\abs{T}-1)!/\abs{T}!^2\leq1/(\abs{T}-1)!$,
    \begin{align}
        \mathbb{E}[\abs{X}^2] &= \sum_{\substack{T\in\mathcal{T} \\ \Psi(T)\neq0}}\frac{\abs{\Psi(T)}^2}{\nu(T)} \notag \\
        &\leq \theta\abs{V}\sum_{\substack{T\in\mathcal{T} \\ \Psi(T)\neq0}}\frac{1}{\abs{\bar{\gamma}_r}(\abs{T}-1)!}\prod_{v \in V(T)}\hat{w}_{\gamma_v} \notag \\
        &\leq \theta\abs{V}\sum_{\gamma\in\mathcal{C}}\frac{1}{\abs{\bar{\gamma}}}\sum_{T\in\mathcal{T}_\gamma}\frac{1}{(\abs{T}-1)!}\prod_{v \in V(T)}\hat{w}_{\gamma_v}. \notag
    \end{align}
    This completes the proof.
\end{proof}

The following lemma establishes that the cluster estimator is an unbiased estimator of $\log(Z_\mathcal{P})$ and bounds its second moment when the polymer model with weights $\hat{w}$ satisfies the condition of Lemma~\ref{lemma:PenroseTreeBound}.

\begin{lemma}
    \label{lemma:SecondMoment}
    Let $\mathcal{P}=(\mathcal{C},w,\sim)$ be an abstract polymer model on a finite set $V$ with a polymer sampler, let $\theta>0$, and let $a>0$ be such that, for all $u \in V$,
    \begin{equation}
        \sum_{\gamma\in\mathcal{C}_u}\hat{w}_\gamma e^{a\abs{\bar{\gamma}}} \leq e^a-1. \notag
    \end{equation}
    Then the output $X$ of the cluster estimator satisfies $\mathbb{E}[X]=\log(Z_\mathcal{P})$ and
    \begin{equation}
        \mathbb{E}[\abs{X}^2] \leq \theta\abs{V}\sum_{u \in V}\sum_{\gamma\in\mathcal{C}_u}\hat{w}_\gamma e^{a\abs{\bar{\gamma}}}. \notag
    \end{equation}
\end{lemma}

\begin{proof}
    We first bound the second moment of $X$. By Lemma~\ref{lemma:PenroseTreeBound} applied to the abstract polymer model $(\mathcal{C},\hat{w},\sim)$ on $V$, for all $\gamma\in\mathcal{C}$,
    \begin{equation}
        \sum_{T\in\mathcal{T}_\gamma}\frac{1}{(\abs{T}-1)!}\prod_{v \in V(T)}\hat{w}_{\gamma_v} \leq \hat{w}_\gamma e^{a\abs{\bar{\gamma}}}. \notag
    \end{equation}
    By Lemma~\ref{lemma:ClusterEstimator},
    \begin{equation}
        \mathbb{E}[\abs{X}^2] \leq \theta\abs{V}\sum_{\gamma\in\mathcal{C}}\frac{\hat{w}_\gamma e^{a\abs{\bar{\gamma}}}}{\abs{\bar{\gamma}}} \leq \theta\abs{V}\sum_{u \in V}\sum_{\gamma\in\mathcal{C}_u}\hat{w}_\gamma e^{a\abs{\bar{\gamma}}}. \notag
    \end{equation}
    Finally, we show that $X$ is an unbiased estimator of $\log(Z_\mathcal{P})$. By Lemma~\ref{lemma:TreeSampler} and Jensen's inequality,
    \begin{equation}
        \sum_{T\in\mathcal{T}}\abs{\Psi(T)} = \mathbb{E}[\abs{X}] \leq \mathbb{E}[\abs{X}^2]^{1/2} < \infty. \notag
    \end{equation}
    By Lemma~\ref{lemma:TreeRepresentation},
    \begin{equation}
        \mathbb{E}[X] = \sum_{T\in\mathcal{T}}\Psi(T) = \log(Z_\mathcal{P}). \notag
    \end{equation}
    This completes the proof.
\end{proof}

\subsection{Partition Function Estimator}
\label{section:PartitionFunctionEstimator}

We now use the cluster estimator to obtain our main result for abstract polymer models.

\begin{theorem}
    \label{theorem:PolymerAlgorithm}
    Let $\mathcal{P}=(\mathcal{C},w,\sim)$ be an abstract polymer model on a finite set $V$ with a polymer sampler of expected runtime at most $\tau$ after preprocessing of expected runtime at most $\tau_0$, and let $\delta>0$ be such that, for all $u \in V$, the polymer sampler outputs $\varnothing$ with probability at least $\delta$. Let $\alpha,\eta>0$ be such that the polymer sampler satisfies the $(\alpha,\eta)$-polymer sampler condition, and let $\theta>0$ be such that $\theta+\log(1+\frac{\eta^2}{\theta})\leq2\alpha$. Then there is a randomised algorithm that, for any $0<\epsilon\leq1$, outputs a multiplicative $\epsilon$-approximation to $Z_\mathcal{P}$ with probability at least $\frac{2}{3}$, in time $O(\tau_0+(1+\abs{V}^2\eta^2\epsilon^{-2})\tau\delta^{-2})$.
\end{theorem}

\begin{proof}
    By the $(\alpha,\eta)$-polymer sampler condition, for all $\gamma\in\mathcal{C}$,
    \begin{equation}
        \hat{w}_\gamma \leq \frac{\eta}{\theta}\abs{w_\gamma}e^{(\theta-\alpha)\abs{\bar{\gamma}}}. \notag
    \end{equation}
    Hence, for all $u \in V$,
    \begin{equation}
        \sum_{\gamma\in\mathcal{C}_u}\hat{w}_\gamma e^{(2\alpha-\theta)\abs{\bar{\gamma}}} \leq \frac{\eta}{\theta}\sum_{\gamma\in\mathcal{C}_u}\abs{w_\gamma}e^{\alpha\abs{\bar{\gamma}}} \leq \frac{\eta^2}{\theta} \leq e^{2\alpha-\theta}-1, \notag
    \end{equation}
    where the last inequality follows from $\theta+\log(1+\frac{\eta^2}{\theta})\leq2\alpha$. By Lemma~\ref{lemma:ClusterEstimator} and Lemma~\ref{lemma:SecondMoment} with $a=2\alpha-\theta$, the cluster estimator with parameter $\theta$ has expected runtime $O(\tau\delta^{-2})$, and its output $X$ satisfies $\mathbb{E}[X]=\log(Z_\mathcal{P})$ and $\mathbb{E}[\abs{X}^2]\leq\abs{V}^2\eta^2$.

    Let $\widehat{X}$ denote the mean of $N=\lceil24\abs{V}^2\eta^2\epsilon^{-2}\rceil$ independent outputs of the cluster estimator. By Chebyshev's inequality,
    \begin{equation}
        \Pr\left[\abs{\log(Z_\mathcal{P})-\widehat{X}}\geq\frac{\epsilon}{2}\right] \leq \frac{4\mathbb{E}[\abs{X}^2]}{N\epsilon^2} \leq \frac{1}{6}. \notag
    \end{equation}
    Let $\widehat{Z} \coloneqq e^{\widehat{X}}$ denote our estimate of $Z_\mathcal{P}$. If $\abs{\log(Z_\mathcal{P})-\widehat{X}}<\frac{\epsilon}{2}$, then
    \begin{equation}
        \abs{Z_\mathcal{P}-\widehat{Z}} = \abs{1-e^{\widehat{X}-\log(Z_\mathcal{P})}}\abs{Z_\mathcal{P}} \leq \left(e^{\epsilon/2}-1\right)\abs{Z_\mathcal{P}} \leq \epsilon\abs{Z_\mathcal{P}}, \notag
    \end{equation}
    where the first inequality follows from $\abs{1-e^z} \leq e^\abs{z}-1$ for all $z\in\mathbb{C}$. Hence, $\widehat{Z}$ is a multiplicative $\epsilon$-approximation to $Z_\mathcal{P}$ with probability at least $\frac{5}{6}$. Since the preprocessing is performed once and shared between the runs of the polymer sampler, the expected runtime of computing $\widehat{Z}$ is at most $\tau'=O(\tau_0+(1+\abs{V}^2\eta^2\epsilon^{-2})\tau\delta^{-2})$. By Markov's inequality, the runtime exceeds $6\tau'$ with probability at most $\frac{1}{6}$. Running the computation for time at most $6\tau'$ therefore yields an algorithm with runtime $O(\tau_0+(1+\abs{V}^2\eta^2\epsilon^{-2})\tau\delta^{-2})$ whose output is a multiplicative $\epsilon$-approximation to $Z_\mathcal{P}$ with probability at least $\frac{2}{3}$. This completes the proof.
\end{proof}

Note that the condition $\theta+\log(1+\frac{\eta^2}{\theta})\leq2\alpha$ in Theorem~\ref{theorem:PolymerAlgorithm} holds with $\theta=\alpha$ whenever $\eta\leq\alpha$, since $\log(1+\frac{\eta^2}{\alpha})\leq\frac{\eta^2}{\alpha}$.

\section{Applications}
\label{section:Applications}

In this section we apply the cluster estimator to establish fast algorithms for approximating the partition function of (1) Pauli spin systems, (2) general quantum spin systems, and (3) geometric spin systems with decaying interactions.

\subsection{Pauli Spin Systems}
\label{section:PauliSpinSystems}

We first consider Pauli spin systems, for which we obtain the following result.

\begin{theorem}
    \label{theorem:PauliSpinSystemAlgorithm}
    There is a fully polynomial randomised approximation scheme for the partition function of Pauli spin systems $\mathcal{S}=(\Phi,\beta)$ on multihypergraphs $G$ of rank at most $k$ and inverse temperature $\beta$ such that
    \begin{equation}
        \abs{\beta} \leq \frac{1}{\max\left\{2\sqrt{e}\norm{\Phi},\sqrt{6e\norm{\Phi}k}\right\}}, \notag
    \end{equation}
    with runtime $O(k\norm{G}+\abs{G}^2\epsilon^{-2})$.
\end{theorem}

We prove Theorem~\ref{theorem:PauliSpinSystemAlgorithm} by showing that the conditions required to apply Theorem~\ref{theorem:PolymerAlgorithm} are satisfied. In particular, we show that (1) the Pauli spin system admits a suitable polymer model representation, (2) the polymer model admits a polymer sampler, and (3) the polymer sampler satisfies the polymer sampler condition.

Let $\mathcal{S}=(\Phi,\beta)$ be a Pauli spin system on a multihypergraph $G$ of rank at most $k$. We consider non-empty sequences $\gamma$ of edges of $G$. We denote the length of $\gamma$ by $\abs{\gamma}$ and its support by $\bar{\gamma}\coloneqq\bigcup_{e\in\gamma}e$. A sequence $\gamma$ is called \emph{connected} if it cannot be partitioned into two non-empty subsequences with disjoint supports. For a sequence $\gamma$, let $P_\gamma$ denote the unique Pauli operator proportional to $\prod_{e\in\gamma}P_e$. A sequence $\gamma$ is called \emph{closed} if $P_\gamma=\mathbb{I}$. We define the \emph{sequence polymer model} of $\mathcal{S}$ to be the abstract polymer model $\mathcal{P}=(\mathcal{C},w,\sim)$ on $V(G)$, where $\mathcal{C}$ is the set of all connected sequences, and $w:\mathcal{C}\to\mathbb{C}$ is defined by
\begin{equation}
    w_\gamma \coloneqq \frac{(-\beta)^\abs{\gamma}}{\abs{\gamma}!}\Tr\left[\prod_{e\in\gamma}\Phi(e)\right]. \notag
\end{equation}
Note that $w_\gamma=0$ unless $\gamma$ is closed. If $\gamma$ is closed, then each vertex of $\bar{\gamma}$ is contained in at least two edges of $\gamma$, since the product of the Pauli operators acting on each vertex is proportional to the identity, and so $\abs{\bar{\gamma}} \leq k\abs{\gamma}/2$.

\begin{lemma}
    \label{lemma:SequencePolymerRepresentation}
    Let $\mathcal{S}=(\Phi,\beta)$ be a Pauli spin system on a multihypergraph $G$, and let $\mathcal{P}=(\mathcal{C},w,\sim)$ be the sequence polymer model of $\mathcal{S}$. Then $Z_\mathcal{S}=Z_\mathcal{P}$.
\end{lemma}

\begin{proof}
    Let $S$ denote the set of all sequences of edges of $G$. By the Taylor series,
    \begin{equation}
        Z_\mathcal{S} = \sum_{\gamma \in S}\frac{(-\beta)^\abs{\gamma}}{\abs{\gamma}!}\Tr\left[\prod_{e\in\gamma}\Phi(e)\right]. \notag
    \end{equation}
    Each sequence in $S$ can be uniquely partitioned into maximally connected subsequences, which form an admissible set of polymers. Each admissible set of polymers $\Gamma$ arises in this way from exactly $(\sum_{\gamma\in\Gamma}\abs{\gamma})!/\prod_{\gamma\in\Gamma}\abs{\gamma}!$ sequences. Hence, by factorising over the polymers in each admissible set,
    \begin{equation}
        Z_\mathcal{S} = \sum_{\Gamma\in\mathcal{G}}\prod_{\gamma\in\Gamma}\frac{(-\beta)^\abs{\gamma}}{\abs{\gamma}!}\Tr\left[\prod_{e\in\gamma}\Phi(e)\right] = \sum_{\Gamma\in\mathcal{G}}\prod_{\gamma\in\Gamma}w_\gamma = Z_\mathcal{P}. \notag
    \end{equation}
    This completes the proof.
\end{proof}

We now introduce a polymer sampler for the sequence polymer model, which is an adaptation of the polymer sampler of Ref.~\cite{putterman2026quantum}.

A \emph{segment} is a closed sequence $\sigma$ such that each non-empty proper prefix $\pi$ of $\sigma$ is not closed and is followed in $\sigma$ by an edge containing the first vertex of $\operatorname{supp}(P_\pi)$. For a sequence $\gamma$ and an edge $e$, we denote by $m_e(\gamma)$ the number of occurrences of $e$ in $\gamma$. We consider the following decomposition of closed connected sequences into segments.

\begin{definition}[Canonical decomposition]
    Let $u \in V(G)$, and let $\gamma$ be a closed connected sequence with $u\in\bar{\gamma}$. Let $M$ be the multiset of edges of $\gamma$. The \emph{canonical decomposition} of $\gamma$ is the sequence $\Sigma_u(\gamma)$ of pairs of a vertex of $G$ and a segment obtained by the following procedure:
    \begin{enumerate}
        \item Initialise an empty sequence $\Sigma$, a queue $Q$ containing $u$, and a set $U=\{u\}$.
        \item While $Q\neq\varnothing$:
        \begin{enumerate}
            \item Remove a vertex $v$ from $Q$.
            \item While $v$ is contained in an edge of $M$:
            \begin{enumerate}
                \item Let $e$ denote the first edge of $M$ containing $v$, remove $e$ from $M$, and initialise a sequence $\sigma=(e)$.
                \item While $\sigma$ is not closed, let $e$ denote the first edge of $M$ containing the first vertex of $\operatorname{supp}(P_\sigma)$, remove $e$ from $M$, and append $e$ to $\sigma$.
                \item Append $(v,\sigma)$ to $\Sigma$, add the vertices of $\bar{\sigma}{\setminus}U$ to $Q$ in order, and add them to $U$.
            \end{enumerate}
        \end{enumerate}
        \item Return $\Sigma$.
    \end{enumerate}
\end{definition}

The following lemma establishes that the canonical decomposition is well defined.

\begin{lemma}
    \label{lemma:CanonicalDecomposition}
    Let $\mathcal{S}=(\Phi,\beta)$ be a Pauli spin system on a multihypergraph $G$ of rank at most $k$, let $u \in V(G)$, and let $\gamma$ be a closed connected sequence with $u\in\bar{\gamma}$. Then the canonical decomposition $\Sigma_u(\gamma)$ is well defined, and the multiset of edges of its segments is the multiset of edges of $\gamma$. Further, $\Sigma_u(\gamma)$ can be computed in expected time $O(k\abs{\gamma}^2)$.
\end{lemma}

\begin{proof}
    We first show that $\Sigma_u(\gamma)$ is well defined. Since $\gamma$ and the segments of $\Sigma$ are closed, and Pauli operators commute up to a phase, the product of the Pauli operators of the edges of $\sigma$ and $M$ is proportional to $\mathbb{I}$. Hence, if $\sigma$ is not closed, then some edge of $M$ contains the first vertex of $\operatorname{supp}(P_\sigma)$. Further, the procedure terminates, since each vertex is added to $Q$ at most once, and each edge added to a segment is removed from $M$. Therefore, $\Sigma_u(\gamma)$ is well defined.

    We next show that the multiset of edges of the segments of $\Sigma_u(\gamma)$ is the multiset of edges of $\gamma$. Since each edge removed from $M$ is added to a segment, it suffices to show that $M=\varnothing$ on termination. Each vertex of $U$ has been removed from $Q$, and so no edge of $M$ intersects $U$. Further, each edge removed from $M$ is contained in $U$, and, since $u\in\bar{\gamma}$, at least one edge has been removed. Hence, the removed edges form a non-empty subsequence of $\gamma$ whose support is disjoint from the support of the edges of $M$. Therefore, since $\gamma$ is connected, $M=\varnothing$.

    Finally, we bound the expected runtime. Each vertex can be processed in expected time $O(1)$ and each edge in expected time $O(k\abs{\gamma})$ using a dictionary~\cite{fredman1984storing} whose keys are the vertices of $\bar{\gamma}$, and which records, for each vertex, whether it is in $U$, the number of edges of $M$ containing it, and the tensor factor of $P_\sigma$ on it. Therefore, since $\abs{\bar{\gamma}} \leq k\abs{\gamma}/2$, the canonical decomposition $\Sigma_u(\gamma)$ can be computed in expected time $O(k\abs{\gamma}^2)$. This completes the proof.
\end{proof}

We now define the sequence sampler, an algorithm for sampling closed connected sequences via their canonical decompositions.

Let $\omega,\delta\in(0,1)$, let $\rho\coloneqq\frac{1-\omega}{(2-\omega)k}$, and let $\operatorname{Geo}(1-\rho)$ denote the geometric distribution that assigns probability $(1-\rho)\rho^j$ to each $j\in\mathbb{N}$. For a non-closed sequence $\sigma$, let $E_\sigma$ denote the set of edges containing the first vertex of $\operatorname{supp}(P_\sigma)$, and let $p_\sigma$ denote the probability distribution on $\{\varnothing\} \cup E_\sigma$ defined by
\begin{equation}
    p_\sigma(e) \coloneqq \omega\frac{\norm{\Phi(e)}}{\norm{\Phi}}+(1-\omega)\mathds{1}_{P_e=P_\sigma}\norm{\Phi(e)}, \notag
\end{equation}
for $e \in E_\sigma$ and $p_\sigma(\varnothing)\coloneqq1-\sum_{e \in E_\sigma}p_\sigma(e)$. Note that $\sum_{e \in E_\sigma}p_\sigma(e)\leq1$, and hence $p_\sigma$ is a valid probability distribution. For each $u \in V(G)$, let $\mu_u$ denote the probability distribution on $\{\varnothing\}\cup\mathcal{C}_u$ defined by
\begin{equation}
    \mu_u(\gamma) \coloneqq \frac{(1-\delta)\prod_{e \in E(G)}m_e(\gamma)!}{\rho\abs{\gamma}!}\left(\frac{\rho(\omega+(1-\omega)\norm{\Phi})}{\omega^2}\right)^\abs{\Sigma_u(\gamma)}(1-\rho)^\abs{\bar{\gamma}}\prod_{e\in\gamma}\frac{\omega\norm{\Phi(e)}}{\norm{\Phi}}, \notag
\end{equation}
for closed $\gamma\in\mathcal{C}_u$, $\mu_u(\gamma)\coloneqq0$ for non-closed $\gamma\in\mathcal{C}_u$, and $\mu_u(\varnothing)\coloneqq1-\sum_{\gamma\in\mathcal{C}_u}\mu_u(\gamma)$.

\begin{definition}[Sequence sampler]
    Let $\mathcal{S}=(\Phi,\beta)$ be a Pauli spin system on a multihypergraph $G$ of rank at most $k$, and let $u \in V(G)$. The \emph{sequence sampler} is the following randomised algorithm:
    \begin{enumerate}
        \item Choose one of the following:
        \begin{enumerate}
            \item With probability $1-\delta$, initialise an empty sequence $\Sigma$, a queue $Q$ containing $u$, and a set $U=\{u\}$.
            \item With probability $\delta$, return $\varnothing$.
        \end{enumerate}
        \item While $Q\neq\varnothing$:
        \begin{enumerate}
            \item Remove a vertex $v$ from $Q$.
            \item Sample $j\sim\operatorname{Geo}(1-\rho)$.
            \item Repeat the following $j+\mathds{1}_{v=u}$ times:
            \begin{enumerate}
                \item Choose one of the following:
                \begin{enumerate}
                    \item For each $e \in E_v$, with probability $\norm{\Phi(e)}/\norm{\Phi}$, initialise a sequence $\sigma=(e)$.
                    \item With probability $1-\sum_{e \in E_v}\norm{\Phi(e)}/\norm{\Phi}$, return $\varnothing$.
                \end{enumerate}
                \item While $\sigma$ is not closed, sample $e \sim p_\sigma$. If $e=\varnothing$, return $\varnothing$. Otherwise, append $e$ to $\sigma$.
                \item Append $(v,\sigma)$ to $\Sigma$, add the vertices of $\bar{\sigma}{\setminus}U$ to $Q$ in order, and add them to $U$.
            \end{enumerate}
        \end{enumerate}
        \item Order the edges of the segments of $\Sigma$ uniformly at random to obtain a sequence $\gamma$. If $\Sigma=\Sigma_u(\gamma)$, return $\gamma$. Otherwise, return $\varnothing$.
    \end{enumerate}
\end{definition}

The following lemma establishes that the sequence sampler is a polymer sampler with output distribution $\mu_u$, and bounds its expected runtime.

\begin{lemma}
    \label{lemma:SequenceSampler}
    Let $\mathcal{S}=(\Phi,\beta)$ be a Pauli spin system on a multihypergraph $G$ of rank at most $k$, let $\omega,\delta\in(0,1)$, and let $u \in V(G)$. Then the sequence sampler is a polymer sampler for the sequence polymer model of $\mathcal{S}$ with output distribution $\mu_u$, and it outputs $\varnothing$ with probability at least $\delta$. Further, it has expected runtime $O(k^2(1-\omega)^{-3})$ after $O(k\norm{G})$ expected preprocessing time.
\end{lemma}

\begin{proof}
    We first show that the output distribution of the sequence sampler is $\mu_u$. Each output of the sequence sampler is a closed connected sequence whose support contains $u$, since each segment is closed, the first edge contains $u$, and each subsequent edge intersects the support of the preceding edges. Fix a closed polymer $\gamma\in\mathcal{C}_u$. By Lemma~\ref{lemma:CanonicalDecomposition}, the sequence sampler outputs $\gamma$ if and only if it constructs the pairs of $\Sigma_u(\gamma)$ and then orders the edges of their segments as in $\gamma$. The sequence sampler initialises $\Sigma$ with probability $1-\delta$, and samples the required number of segments at each vertex of $\bar{\gamma}$ with probability $(1-\rho)^\abs{\bar{\gamma}}\rho^{\abs{\Sigma_u(\gamma)}-1}$. For each pair $(v,\sigma)$, the first edge $e$ of $\sigma$ is chosen with probability $\norm{\Phi(e)}/\norm{\Phi}$, the last edge $e$ with probability $\norm{\Phi(e)}(\omega/\norm{\Phi}+1-\omega)$, and each other edge $e$ with probability $\omega\norm{\Phi(e)}/\norm{\Phi}$. Hence, each pair is constructed with probability
    \begin{equation}
        \frac{\omega+(1-\omega)\norm{\Phi}}{\omega^2}\prod_{e\in\sigma}\frac{\omega\norm{\Phi(e)}}{\norm{\Phi}}. \notag
    \end{equation}
    Further, the edges are ordered as in $\gamma$ with probability $\prod_{e \in E(G)}m_e(\gamma)!/\abs{\gamma}!$. Therefore, since the multiset of edges of the segments of $\Sigma_u(\gamma)$ is the multiset of edges of $\gamma$, the sequence sampler outputs $\gamma$ with probability
    \begin{equation}
        (1-\delta)(1-\rho)^\abs{\bar{\gamma}}\rho^{\abs{\Sigma_u(\gamma)}-1}\left(\frac{\omega+(1-\omega)\norm{\Phi}}{\omega^2}\right)^\abs{\Sigma_u(\gamma)}\frac{\prod_{e \in E(G)}m_e(\gamma)!}{\abs{\gamma}!}\prod_{e\in\gamma}\frac{\omega\norm{\Phi(e)}}{\norm{\Phi}} = \mu_u(\gamma). \notag
    \end{equation}
    Otherwise, it outputs $\varnothing$, which it does with probability at least $\delta$.

    We next show that the sequence sampler is a polymer sampler. Each $\gamma\in\mathcal{C}_u$ with $w_\gamma\neq0$ is closed, and so satisfies $\mu_u(\gamma)>0$. Further, the support and the weight of an output sequence $\gamma$ can be computed in expected time $O(k\abs{\gamma})$, and, by Lemma~\ref{lemma:CanonicalDecomposition}, $\mu_x(\gamma)$ can be computed for all $x\in\bar{\gamma}$ in expected time $O(k^2\abs{\gamma}^3)$, since $\abs{\bar{\gamma}} \leq k\abs{\gamma}/2$.

    Finally, we bound the expected runtime of the sequence sampler. For each segment $\sigma$, the random variable $\abs{\sigma}-2$ is stochastically dominated by a $\operatorname{Geo}(1-\omega)$ random variable, since each edge after the first does not close it with probability at most $\omega$. Hence, $\mathbb{E}[\abs{\sigma}]\leq(2-\omega)/(1-\omega)$ and $\mathbb{E}[\abs{\sigma}^3]=O((1-\omega)^{-3})$. Further, each segment $\sigma$ adds at most $k\abs{\sigma}/2-1$ vertices to $Q$, since $\sigma$ is closed and its first edge contains a vertex of $U$, and the number of segments sampled at each of these vertices is an independent $\operatorname{Geo}(1-\rho)$ random variable, with expectation $\rho/(1-\rho)$. Hence, the number $S$ of segments sampled at the vertices added to $Q$ by each segment satisfies
    \begin{equation}
        \mathbb{E}[S] \leq \frac{\rho}{1-\rho}\left(\frac{k(2-\omega)}{2(1-\omega)}-1\right) = \frac{1-2\rho}{2(1-\rho)} \leq \frac{1}{2}. \notag
    \end{equation}
    Further, a sum of $m$ independent $\operatorname{Geo}(1-\rho)$ random variables has third moment $O((1+m\rho)^3)$. Hence, since $k\rho\leq1-\omega$,
    \begin{equation}
        \mathbb{E}[S^3] = O\left(\mathbb{E}\left[(1+(1-\omega)\abs{\sigma})^3\right]\right) = O(1). \notag
    \end{equation}
    For a segment $\sigma$, let $L_\sigma$ denote the total length of $\sigma$ and of all segments descending from it. Then $L_\sigma$ is stochastically dominated by $\abs{\sigma}$ plus a sum of $S$ independent copies of $L_\sigma$. By taking expectations, $\mathbb{E}[L_\sigma]\leq\mathbb{E}[\abs{\sigma}]+\mathbb{E}[S]\mathbb{E}[L_\sigma]$, and so $\mathbb{E}[L_\sigma]\leq2\mathbb{E}[\abs{\sigma}]=O((1-\omega)^{-1})$. Similarly, by taking third moments and applying H\"older's inequality,
    \begin{equation}
        \mathbb{E}[L_\sigma^3] \leq \frac{1}{2}\mathbb{E}[L_\sigma^3]+O\left(\frac{\mathbb{E}[L_\sigma^3]^{2/3}}{1-\omega}+\frac{\mathbb{E}[L_\sigma^3]^{1/3}}{(1-\omega)^2}+\frac{1}{(1-\omega)^3}\right), \notag
    \end{equation}
    and so $\mathbb{E}[L_\sigma^3]=O((1-\omega)^{-3})$. Therefore, the total length $L$ of the segments, which is stochastically dominated by a sum of independent copies of $L_\sigma$, satisfies $\mathbb{E}[L^3]=O((1-\omega)^{-3})$. The segments can be constructed in expected time $O(k^2L^2)$ after $O(k\norm{G})$ expected preprocessing time via the alias method~\cite{walker1977efficient, vose1991linear} and a dictionary indexing the edges by their Pauli operators~\cite{fredman1984storing}. Further, the canonical decomposition $\Sigma_u(\gamma)$ of the resulting sequence $\gamma$ and $\mu_x(\gamma)$ for all $x\in\bar{\gamma}$ can be computed in expected time $O(k^2L^3)$. Hence, the sequence sampler has expected runtime $O(k^2(1-\omega)^{-3})$. This completes the proof.
\end{proof}

The following lemma establishes that the sequence sampler satisfies the polymer sampler condition.

\begin{lemma}
    \label{lemma:SequenceSamplerCondition}
    Let $\mathcal{S}=(\Phi,\beta)$ be a Pauli spin system on a multihypergraph $G$ of rank at most $k$, let $\omega,\delta\in(0,1)$ and $\alpha>0$, and let $\rho=\frac{1-\omega}{(2-\omega)k}$. Let $\beta$ be such that
    \begin{equation}
        \abs{\beta}^2\norm{\Phi}e^{\alpha k} \leq \min\left\{\frac{\omega^2}{\norm{\Phi}},\rho(1-\omega)\right\}(1-\rho)^k. \notag
    \end{equation}
    Then the sequence sampler satisfies the $(\alpha,\eta)$-polymer sampler condition with
    \begin{equation}
        \eta = \frac{\abs{\beta}^2\norm{\Phi}e^{\alpha k}}{(1-\omega)(1-\delta)(1-\rho)^k}. \notag
    \end{equation}
\end{lemma}

\begin{proof}
    Fix a polymer $\gamma\in\mathcal{C}$ and a vertex $u\in\bar{\gamma}$. If $\gamma$ is not closed, then $w_\gamma=0$, and so $\mu_u(\gamma)\geq\abs{w_\gamma}e^{\alpha\abs{\bar{\gamma}}}/\eta$ holds trivially. Hence, we may assume that $\gamma$ is closed. Then, by Lemma~\ref{lemma:CanonicalDecomposition}, $\abs{\gamma}=\sum_{(v,\sigma)\in\Sigma_u(\gamma)}\abs{\sigma}\geq2\abs{\Sigma_u(\gamma)}$, since each segment has length at least $2$. By Lemma~\ref{lemma:SequenceSampler},
    \begin{align}
        \frac{\abs{w_\gamma}e^{\alpha\abs{\bar{\gamma}}}}{\mu_u(\gamma)} &\leq \frac{\rho}{1-\delta}\left(\frac{\abs{\beta}\norm{\Phi}}{\omega}\right)^\abs{\gamma}\left(\frac{e^\alpha}{1-\rho}\right)^\abs{\bar{\gamma}}\left(\frac{\omega^2}{\rho(\omega+(1-\omega)\norm{\Phi})}\right)^\abs{\Sigma_u(\gamma)} \notag \\
        &\leq \frac{\rho}{1-\delta}\left(\frac{\abs{\beta}\norm{\Phi}e^{\alpha k/2}}{\omega(1-\rho)^{k/2}}\right)^\abs{\gamma}\left(\frac{\omega^2}{\rho(1-\omega)\norm{\Phi}}\right)^\abs{\Sigma_u(\gamma)} \notag \\
        &\leq \frac{\rho}{1-\delta}\left(\frac{\abs{\beta}^2\norm{\Phi}e^{\alpha k}}{\rho(1-\omega)(1-\rho)^k}\right)^\abs{\Sigma_u(\gamma)} \notag \\
        &\leq \eta, \notag
    \end{align}
    where the first inequality follows from $\abs{w_\gamma}\leq\abs{\beta}^\abs{\gamma}\prod_{e\in\gamma}\norm{\Phi(e)}/\abs{\gamma}!$ and $\prod_{e \in E(G)}m_e(\gamma)!\geq1$, the second inequality follows from $\abs{\bar{\gamma}} \leq k\abs{\gamma}/2$, the third inequality follows from $\abs{\gamma}\geq2\abs{\Sigma_u(\gamma)}$, since by assumption $\abs{\beta}^2\norm{\Phi}e^{\alpha k}\leq\omega^2(1-\rho)^k/\norm{\Phi}$, and the last inequality follows from $\abs{\Sigma_u(\gamma)}\geq1$, since by assumption $\abs{\beta}^2\norm{\Phi}e^{\alpha k}\leq\rho(1-\omega)(1-\rho)^k$. This completes the proof.
\end{proof}

We now prove Theorem~\ref{theorem:PauliSpinSystemAlgorithm}.

\begin{proof}[Proof of Theorem~\ref*{theorem:PauliSpinSystemAlgorithm}]
    Let $\mathcal{P}=(\mathcal{C},w,\sim)$ be the sequence polymer model of $\mathcal{S}$, so that $Z_\mathcal{S}=Z_\mathcal{P}$ by Lemma~\ref{lemma:SequencePolymerRepresentation}. Let $\omega=\delta=\frac{1}{2}$, $\alpha=\frac{1}{k}+\log(1-\frac{1}{3k})$, and $\theta=\frac{2}{3k}$. Then $\rho=\frac{1}{3k}$ and $\alpha>0$. By Lemma~\ref{lemma:SequenceSampler}, the sequence sampler is a polymer sampler for $\mathcal{P}$ with expected runtime $O(k^2)$ after $O(k\norm{G})$ expected preprocessing time, and it outputs $\varnothing$ with probability at least $\frac{1}{2}$. Further, by assumption,
    \begin{equation}
        \abs{\beta}^2\norm{\Phi}e^{\alpha k} = e\abs{\beta}^2\norm{\Phi}(1-\rho)^k \leq \min\left\{\frac{1}{4\norm{\Phi}},\frac{1}{6k}\right\}(1-\rho)^k = \min\left\{\frac{\omega^2}{\norm{\Phi}},\rho(1-\omega)\right\}(1-\rho)^k. \notag
    \end{equation}
    By Lemma~\ref{lemma:SequenceSamplerCondition}, the sequence sampler satisfies the $(\alpha,\eta)$-polymer sampler condition with $\eta=4e\abs{\beta}^2\norm{\Phi}\leq\theta$. Further,
    \begin{equation}
        \theta+\log\left(1+\frac{\eta^2}{\theta}\right) \leq \frac{2}{3k}+\log\left(1+\frac{2}{3k}\right) \leq \frac{2}{k}+2\log\left(1-\frac{1}{3k}\right) = 2\alpha, \notag
    \end{equation}
    where the first inequality follows from $\eta\leq\theta$, and the second inequality holds for all $k\in\mathbb{Z}^+$. By Theorem~\ref{theorem:PolymerAlgorithm}, there is a fully polynomial randomised approximation scheme for $Z_\mathcal{S}$ with runtime $O(k\norm{G}+\abs{G}^2\epsilon^{-2})$. This completes the proof.
\end{proof}

\subsection{General Spin Systems}
\label{section:GeneralSpinSystems}

We now consider general quantum spin systems, for which we obtain the following result.

\begin{theorem}
    \label{theorem:GeneralSpinSystemAlgorithm}
    Fix $k\in\mathbb{Z}^+$. There is a fully polynomial randomised approximation scheme for the partition function of quantum spin systems $\mathcal{S}=(\Phi,\beta)$ on multihypergraphs $G$ of rank at most $k$ and inverse temperature $\beta$ such that
    \begin{equation}
        \abs{\beta} \leq \frac{1}{2^{k+1}\sqrt{e}\norm{\Phi}}, \notag
    \end{equation}
    with runtime $O(\norm{G}+\abs{G}^2\epsilon^{-2})$.
\end{theorem}

We prove Theorem~\ref{theorem:GeneralSpinSystemAlgorithm} by reducing to Pauli spin systems and applying Theorem~\ref{theorem:PauliSpinSystemAlgorithm}. In particular, we show that (1) the quantum spin system admits a suitable Pauli spin system representation, and (2) this representation satisfies the conditions of Theorem~\ref{theorem:PauliSpinSystemAlgorithm}.

Let $\mathcal{S}=(\Phi,\beta)$ be a quantum spin system on a multihypergraph $G$. We expand the Hamiltonian of $\mathcal{S}$ as $H_\mathcal{S}=\sum_{P\in\mathsf{P}(V(G))}h_PP$, where $h_P\coloneqq\Tr[PH_\mathcal{S}]$. We define the \emph{Pauli spin system} of $\mathcal{S}$ to be the Pauli spin system $\mathcal{S}_\circ=(\Phi_\circ,\beta_\circ)$ on the multihypergraph $G_\circ$ with Hamiltonian $H_{\mathcal{S}_\circ}\coloneqq(H_\mathcal{S}-h_\mathbb{I}\mathbb{I})/\norm{\Phi}$ and inverse temperature $\beta_\circ\coloneqq\norm{\Phi}\beta$. Note that $G_\circ$ has one edge $\operatorname{supp}(P)$ for each $P\in\mathsf{P}(V(G)){\setminus}\{\mathbb{I}\}$ with $h_P\neq0$. The interaction $h_PP/\norm{\Phi}$ on this edge has norm at most one, since $\abs{h_P}\leq\sum_{e \in E_v}\norm{\Phi(e)}\leq\norm{\Phi}$ for each $v\in\operatorname{supp}(P)$.

The following lemma expresses the partition function of $\mathcal{S}$ in terms of that of its Pauli spin system, and bounds the rank and size of $G_\circ$ and the norm of $\Phi_\circ$.

\begin{lemma}
    \label{lemma:PauliSpinSystemRepresentation}
    Let $\mathcal{S}=(\Phi,\beta)$ be a quantum spin system on a multihypergraph $G$ of rank at most $k$, and let $\mathcal{S}_\circ=(\Phi_\circ,\beta_\circ)$ be the Pauli spin system of $\mathcal{S}$ on the multihypergraph $G_\circ$. Then $Z_\mathcal{S}=e^{-\beta h_\mathbb{I}}Z_{\mathcal{S}_\circ}$. Further, $G_\circ$ has rank at most $k$ and size at most $4^k\norm{G}$, and $\norm{\Phi_\circ}\leq2^k$.
\end{lemma}

\begin{proof}
    By definition, $\beta H_\mathcal{S}=\beta h_\mathbb{I}\mathbb{I}+\beta_\circ H_{\mathcal{S}_\circ}$, and hence $Z_\mathcal{S}=e^{-\beta h_\mathbb{I}}Z_{\mathcal{S}_\circ}$. Each edge of $G_\circ$ is contained in an edge of $G$, since $\Tr[P\Phi(e)]=0$ unless $P\in\mathsf{P}(e)$. Hence, since $\abs{\mathsf{P}(e)}=4^\abs{e}$, the multihypergraph $G_\circ$ has rank at most $k$ and size at most $4^k\norm{G}$. By the Cauchy--Schwarz inequality and the orthonormality of the Pauli operators, for each $e \in E(G)$,
    \begin{equation}
        \sum_{P\in\mathsf{P}(e)}\abs{\Tr[P\Phi(e)]} \leq 2^\abs{e}\left(\sum_{P\in\mathsf{P}(e)}\abs{\Tr[P\Phi(e)]}^2\right)^{1/2} = 2^\abs{e}\Tr\left[\Phi(e)^2\right]^{1/2} \leq 2^k\norm{\Phi(e)}. \notag
    \end{equation}
    Hence, for each $v \in V(G)$, the sum of the norms of the interactions of $\mathcal{S}_\circ$ on the edges containing $v$ satisfies
    \begin{equation}
        \sum_{\substack{P\in\mathsf{P}(V(G)){\setminus}\{\mathbb{I}\} \\ v\in\operatorname{supp}(P)}}\frac{\abs{h_P}}{\norm{\Phi}} \leq \frac{1}{\norm{\Phi}}\sum_{e \in E_v}\sum_{P\in\mathsf{P}(e)}\abs{\Tr[P\Phi(e)]} \leq 2^k, \notag
    \end{equation}
    and so $\norm{\Phi_\circ}\leq2^k$. This completes the proof.
\end{proof}

We now prove Theorem~\ref{theorem:GeneralSpinSystemAlgorithm}.

\begin{proof}[Proof of Theorem~\ref*{theorem:GeneralSpinSystemAlgorithm}]
    Let $\mathcal{S}_\circ=(\Phi_\circ,\beta_\circ)$ be the Pauli spin system of $\mathcal{S}$ on the multihypergraph $G_\circ$. By Lemma~\ref{lemma:PauliSpinSystemRepresentation}, $Z_\mathcal{S}=e^{-\beta h_\mathbb{I}}Z_{\mathcal{S}_\circ}$, the multihypergraph $G_\circ$ has rank at most $k$ and size at most $4^k\norm{G}$, and $\norm{\Phi_\circ}\leq2^k$. Hence, by assumption,
    \begin{equation}
        \abs{\beta_\circ} \leq \frac{1}{2^{k+1}\sqrt{e}} \leq \frac{1}{\max\left\{2\sqrt{e}\norm{\Phi_\circ},\sqrt{6e\norm{\Phi_\circ}k}\right\}}. \notag
    \end{equation}
    Further, $\mathcal{S}_\circ$ can be constructed in expected time $O(\norm{G})$ using a dictionary indexed by Pauli operators~\cite{fredman1984storing}. By Theorem~\ref{theorem:PauliSpinSystemAlgorithm} applied to $\mathcal{S}_\circ$, and since $\norm{G_\circ}\leq4^k\norm{G}$, there is a fully polynomial randomised approximation scheme for $Z_\mathcal{S}$ with runtime $O(\norm{G}+\abs{G}^2\epsilon^{-2})$. This completes the proof.
\end{proof}

\subsection{Geometric Spin Systems}
\label{section:GeometricSpinSystems}

We finally consider geometric spin systems with decaying interactions. Let $\kappa,D>0$, let $G$ be a multihypergraph of rank at most $2$, and let $d$ be a metric on $V(G)$ such that $d(u,v)\geq1$ for all distinct $u,v \in V(G)$. For $v \in V(G)$ and $r\geq1$, we denote by $N_v(r)$ the number of vertices $u \in V(G){\setminus}\{v\}$ with $d(u,v) \leq r$. A quantum spin system $\mathcal{S}=(\Phi,\beta)$ on $G$ is called a \emph{$(\kappa,D)$-geometric spin system} if $N_v(r)\leq\kappa r^D$ for all $v \in V(G)$ and all $r\geq1$. For example, if $D\in\mathbb{Z}^+$, $V(G)\subseteq\mathbb{Z}^D$, and $d$ is the Euclidean distance, then every quantum spin system on $G$ is a $(3^D,D)$-geometric spin system. For $\zeta>0$, a $(\kappa,D)$-geometric spin system $\mathcal{S}=(\Phi,\beta)$ has \emph{$\zeta$-decaying interactions} if, for all $v \in V(G)$,
\begin{equation}
    \sum_{\substack{e \in E(G) \\ e=\{v\}}}\norm{\Phi(e)} \leq 1, \notag
\end{equation}
and, for all distinct $u,v \in V(G)$,
\begin{equation}
    \sum_{\substack{e \in E(G) \\ e=\{u,v\}}}\norm{\Phi(e)} \leq \frac{1}{d(u,v)^\zeta}. \notag
\end{equation}
Our result for geometric spin systems with decaying interactions is as follows.

\begin{corollary}
    \label{corollary:GeometricAlgorithm}
    Fix $\kappa,D>0$ and $\zeta>D$. There is a fully polynomial randomised approximation scheme for the partition function of $(\kappa,D)$-geometric spin systems $\mathcal{S}=(\Phi,\beta)$ on multihypergraphs $G$ with $\zeta$-decaying interactions and inverse temperature $\beta$ such that
    \begin{equation}
        \abs{\beta} \leq \frac{1}{8\sqrt{e}\left(1+\kappa\zeta/(\zeta-D)\right)}, \notag
    \end{equation}
    with runtime $O(\norm{G}+\abs{G}^2\epsilon^{-2})$.
\end{corollary}

\begin{proof}
    For each vertex $v \in V(G)$, since $d(u,v)\geq1$ for all $u \in V(G){\setminus}\{v\}$,
    \begin{equation}
        \sum_{u \in V(G){\setminus}\{v\}}\frac{1}{d(u,v)^\zeta} = \sum_{u \in V(G){\setminus}\{v\}}\int_{d(u,v)}^\infty\frac{\zeta}{r^{\zeta+1}}dr = \int_1^\infty\frac{\zeta N_v(r)}{r^{\zeta+1}}dr \leq \kappa\zeta\int_1^\infty r^{D-\zeta-1}dr = \frac{\kappa\zeta}{\zeta-D}. \notag
    \end{equation}
    Hence, since $G$ has rank at most $2$ and $\mathcal{S}$ has $\zeta$-decaying interactions, $\norm{\Phi}\leq1+\kappa\zeta/(\zeta-D)$, and so, by assumption, $\abs{\beta}\leq1/(8\sqrt{e}\norm{\Phi})$. By Theorem~\ref{theorem:GeneralSpinSystemAlgorithm} with $k=2$, there is a fully polynomial randomised approximation scheme for $Z_\mathcal{S}$ with runtime $O(\norm{G}+\abs{G}^2\epsilon^{-2})$. This completes the proof.
\end{proof}

Note that the condition $\zeta>D$ in Corollary~\ref{corollary:GeometricAlgorithm} ensures that $\norm{\Phi}$ is bounded independently of $\abs{G}$. This is not the case in general for $\zeta \leq D$. For example, if $D\in\mathbb{Z}^+$ and $d$ is the Euclidean distance, then $\sum_{u\in\mathbb{Z}^D{\setminus}\{v\}}d(u,v)^{-\zeta}$ diverges for all $v\in\mathbb{Z}^D$ whenever $\zeta \leq D$.

\section{Conclusion \& Outlook}
\label{section:ConclusionOutlook}

We have established a fully polynomial randomised approximation scheme for the partition function of quantum spin systems on $n$ qubits with $k$-local Pauli interactions at inverse temperature $\abs{\beta}\leq1/\max\{2\sqrt{e}\norm{\Phi},\sqrt{6e\norm{\Phi}k}\}$, with runtime $O(n^2\epsilon^{-2})$ after linear-time preprocessing. We extended our result to general quantum spin systems with $k$-local interactions at inverse temperature $\abs{\beta}\leq1/(2^{k+1}\sqrt{e}\norm{\Phi})$, including $2$-local spin systems in $D$ dimensions whose interactions decay polynomially in the distance with exponent $\zeta>D$. Our approach is based on importance sampling of the cluster expansion of abstract polymer models via the tree-graph identity of Penrose. The resulting estimator is unbiased, and requires neither a truncation of the cluster expansion nor the computation of Ursell functions.

Our approach can also be applied to thermal expectation values of local observables, which can be expressed as sums over clusters rooted at the observable. Sampling trees rooted at the observable yields an unbiased estimator whose second moment is independent of the number of qubits, and hence an additive $\epsilon$-approximation in time $O(\epsilon^{-2})$ after linear-time preprocessing for fixed $k$. More broadly, our approach applies to any abstract polymer model that admits a suitable polymer sampler.

Several natural questions remain open. First, for fixed $k$, our condition on the inverse temperature is optimal up to a constant factor under the assumption that $\mathrm{RP}\neq\mathrm{NP}$, and it would be interesting to determine whether the constants can be improved. Second, it would be interesting to obtain fast algorithms in other settings in which the polymer weights are complex, such as stable quantum perturbations of classical spin systems at low temperature~\cite{helmuth2023efficient} and weakly-interacting quantum spin systems at arbitrary temperature~\cite{mann2026efficient}. Finally, it would be interesting to determine whether our approach yields fast algorithms for approximately sampling from the thermal distribution over a classical spin space, as obtained for stoquastic spin systems at high temperature~\cite{mann2026afast}.

\section*{Acknowledgements}

RLM was supported by the ARC Training Centre for Future Leaders in Quantum Computing (FLiQC), project number IC240100009.

\bibliography{bibliography}

\end{document}